\documentclass[pdflatex,sn-mathphys-num]{sn-jnl}

\usepackage{graphicx}
\usepackage{amsmath,amssymb,amsfonts}
\usepackage{amsthm}
\usepackage{bm}
\usepackage[title]{appendix}
\usepackage{xcolor}
\usepackage{booktabs}
\usepackage[normalem]{ulem}
\usepackage{comment}
\DeclareRobustCommand{\rdel}[1]{\leavevmode\bgroup\markoverwith{\textcolor{red}{\rule[0.55ex]{2pt}{0.6pt}}}\ULon{#1}}
\DeclareRobustCommand{\bdel}[1]{\leavevmode\bgroup\markoverwith{\textcolor{blue}{\rule[0.55ex]{2pt}{0.6pt}}}\ULon{#1}}

\newcommand{\lout}{g\lambda_{\mathrm{out}}}

\theoremstyle{thmstyleone}

\begin{document}

\title[Optimal excitatory fractions under Dale's principle]{Optimal excitatory fractions in bio-inspired neural network models respecting Dale's principle}

\author*[1,2]{\fnm{Diego} \sur{Febbe}}\email{diego.febbe@unifi.it}
\author[1,2]{\fnm{Lorenzo} \sur{Buffoni}}
\author[1,2]{\fnm{Lorenzo} \sur{Chicchi}}
\author[1,2]{\fnm{Duccio} \sur{Fanelli}}
\author[3]{\fnm{Feliciano Giuseppe} \sur{Pacifico}}
\author[1,2]{\fnm{Gianluca} \sur{Peri}}

\affil*[1]{\orgdiv{Dipartimento di Fisica e Astronomia}, \orgname{Universit\`a degli Studi di Firenze}, \orgaddress{\city{Sesto Fiorentino}, \country{Italy}}}
\affil[2]{\orgname{INFN, Sezione di Firenze}, \orgaddress{\city{Sesto Fiorentino}, \country{Italy}}}
\affil[3]{\orgdiv{Dipartimento di Informatica}, \orgname{Universit\`a di Pisa}, \orgaddress{\city{Pisa}, \country{Italy}}}

\abstract{Biological neural circuits process information through their dynamics, and their connectivity obeys Dale's principle, according to which each neuron is either excitatory or inhibitory. In this work we investigate whether a dynamical system that incorporates these two features can still operate as a learning machine, and how its performance depends on the relative proportion of excitatory and inhibitory neurons. To this end we consider a continuous-variable firing-rate network with fixed random couplings that comply with Dale's principle, and we employ it as a reservoir for image classification. Each image is encoded in the initial state of a subset of neurons; the network evolves freely for a short time, and only a linear readout is trained, so that no backpropagation is needed. The classification accuracy turns out to depend sharply on the fraction of excitatory neurons. It peaks at a slight excess of excitation, where the network also performs slightly better than an otherwise identical network without sign constraints. The optimal composition is the same for two different image datasets, and it depends on the time available for processing: the shorter the time, the stronger the excess of excitation required. We explain this dependence through the spectrum of the connectivity matrix. When inhibitory synapses are stronger than excitatory ones, as observed in cortex, the optimum shifts towards the excitatory fraction measured in cortical tissue.}


\maketitle

\section{Introduction}

Over the last decade deep learning has become the dominant paradigm of artificial intelligence~\cite{lecun2015deep}, from the large-scale image recognition achieved by convolutional networks~\cite{lecun1998gradient,krizhevsky2012imagenet,he2016deep} to the transformer architectures~\cite{vaswani2017attention} at the core of modern large language models~\cite{brown2020language}. Although neural networks were originally inspired by the brain, their development has progressively drifted away from biology.

Training is perhaps the clearest example of this drift. Backpropagation~\cite{rumelhart1986learning} is remarkably effective, but it relies on a precise and symmetric backward flow of error signals through the whole network, a mechanism that is hard to reconcile with what is known about synaptic plasticity~\cite{crick1989recent,lillicrap2020backpropagation}. It is also computationally and energetically demanding when deployed at scale~\cite{strubell2019energy}.

Biological neural systems operate in a rather different way. Neurons can be described as dynamical units coupled through synapses, and an external stimulus perturbs the state of a recurrent circuit whose subsequent evolution transforms and maintains the information~\cite{dayan2001theoretical,vyas2020computation}. A classic description of this dynamics is provided by the continuous-variable firing-rate (CVFR) model~\cite{wilson1972excitatory,hopfield1984neurons,sompolinsky1988chaos}, in which each neuron is characterized by a state variable that relaxes in time while being driven by the firing rates of the other neurons.

Building on this viewpoint, a recent line of work has developed learning machines in which classification is recast as steering the trajectory of a system of coupled ordinary differential equations towards planted attractors~\cite{pacifico2026exact,pacifico2026approximating}, mapping the data to the assigned labels. The approach has been applied to the CVFR model, also in the presence of noise~\cite{chicchi2025deterministic}, to Wilson--Cowan metapopulations~\cite{marino2025learning}, and to stochastic coupled systems that can both classify and generate~\cite{gagliani2026train}. In all these studies the couplings among the units are learned by training.

In this paper we keep the dynamical-systems perspective but take a complementary route: we introduce a key structural constraint of biological circuits, and we avoid backpropagation altogether by resorting to reservoir computing~\cite{jaeger2001echo,maass2002real,lukosevicius2009reservoir,tanaka2019recent}. In a reservoir, a fixed random recurrent network transforms the input through its own dynamics, and only a linear readout is learned, in closed form. This scheme may bear some affinity with phenomena observed in the brain, in which the response to a stimulus builds on activity patterns already present in the circuit. Cortical circuits display a rich spontaneous activity, generated by the circuit itself rather than by a stimulus, and sensory responses largely reuse it: spontaneous states resembling orientation maps emerge in the visual cortex~\cite{kenet2003spontaneously}, spontaneous population events outline the space of the possible sensory responses~\cite{luczak2009spontaneous}, and spontaneous and evoked activity become more similar during development~\cite{berkes2011spontaneous}. In the same spirit, the computational power of cortical networks has been ascribed to the rich, high-dimensional dynamics that they generate, which downstream neurons can read out linearly~\cite{buonomano2009state,rigotti2013importance}, and prefrontal activity has been modelled directly as a reservoir~\cite{enel2016reservoir}. A reservoir follows the same logic: the input is processed by dynamics that the network possesses because of its own random structure, and learning is confined to the readout. It thus offers the simplest setting in which the computational role of the network dynamics, and of its excitatory--inhibitory organization, can be isolated.

The structural constraint we consider is Dale's principle~\cite{dale1935pharmacology,eccles1954cholinergic,strata1999dale}, which states that a neuron releases the same neurotransmitters at all its synapses. As a consequence, all the outgoing connections of a neuron share the same sign, and each neuron is either excitatory (E) or inhibitory (I). In the neocortex roughly 80\% of the neurons are excitatory~\cite{braitenberg1998cortex,markram2004interneurons}, while inhibitory connections are typically stronger~\cite{packer2011dense,xue2014equalizing}. According to the theory of balanced networks~\cite{vanvreeswijk1996chaos,brunel2000dynamics}, and as observed in vivo~\cite{haider2006neocortical}, the large excitatory and inhibitory inputs received by a neuron largely compensate each other, leaving a net input much smaller than either of the two contributions. As we shall see, the networks that perform best in our setting are of this kind, being nearly balanced with a small residual excess of excitation.

Excitatory and inhibitory populations have long been a central ingredient of the models with which physicists study the brain through the tools of statistical mechanics and dynamical systems~\cite{burioni2026complex}. Networks of excitatory and inhibitory neurons account for the spontaneous and selective activity of cortical modules~\cite{amit1997model,brunel2000dynamics}, and the interplay between the two populations shapes their collective behaviour, from the asynchronous and chaotic states of rate and spiking networks~\cite{vanvreeswijk1996chaos,kadmon2015transition,mastrogiuseppe2017intrinsically} to collective oscillations~\cite{divolo2018transition} and the critical neuronal avalanches observed in cortical tissue~\cite{dearcangelis2006self,lombardi2012balance}. In these works, however, the network is studied for its own dynamics, rather than as a device that performs a computational task.

Dale's principle also leaves a clear signature in random-matrix theory. A sign-constrained connectivity matrix has a non-zero mean, which produces an eigenvalue isolated from the bulk of the spectrum~\cite{rajan2006eigenvalue}. Sign constraints are moreover known to make recurrent networks harder to train by gradient descent~\cite{song2016training,cornford2021learning}.

The goal of this work is twofold. On the one hand, we want to verify that a dynamical system endowed with these biologically inspired features can still work as a learning machine on a standard classification task. On the other hand, we aim at characterizing its properties, by asking whether an optimal fraction of excitatory neurons exists, how it depends on the parameters of the model, and how it compares with biological values. We find that such an optimum does exist, and that its position is controlled by a single, interpretable quantity, the net excitation of the network. In this perspective, Dale's principle may be the biological mechanism through which a circuit sets its net excitation.

The paper is organized as follows. Section~\ref{sec:model} introduces the model and the task. In Section~\ref{sec:optimum} we show the optimal excitatory fraction and its robustness across network sizes and datasets. In Section~\ref{sec:time} we show that the optimum moves with the processing time, and in Section~\ref{sec:spectrum} we explain this dependence through the spectrum of the connectivity matrix. The same analysis predicts how the optimum depends on the strength of inhibition and on the network size (Section~\ref{sec:composition}). Conclusions are drawn in Section~\ref{sec:conclusions}, and a mean-field description of the population of neurons, which accounts for the dependence of the optimum on the processing time, is given in Appendix~\ref{app:meanfield}.

\section{Model and task}\label{sec:model}

\paragraph{Dynamics.} We consider a network of $N$ neurons, each described by a scalar variable $x_i(t)$, which can be interpreted as the synaptic current of neuron $i$~\cite{chicchi2025deterministic}. Its evolution is governed by the CVFR equations
\begin{equation}
\tau\,\frac{dx_i}{dt}=-x_i+g\sum_{j=1}^{N}A_{ij}\,f(x_j)+b_i,\qquad f(x)=\max(\tanh x,\,0),
\label{eq:model}
\end{equation}
where $f(x_i)$ is the firing rate of neuron $i$. The activation function has a threshold-like behaviour that mimics neuronal activation: the neuron is silent below threshold, and its rate saturates for strong inputs. Rates are non-negative, as required for Dale's principle to be meaningful: with a signed activation such as $\tanh$, a negative rate would turn the effect of an excitatory neuron into an inhibitory one, and vice versa. $A_{ij}$ is the synaptic weight from neuron $j$ to neuron $i$, $g$ a global coupling gain and $b_i\sim\mathcal N(0,1)$ a fixed random bias. Time is measured in units of the relaxation time $\tau$ of a single neuron, i.e.\ we set $\tau=1$, and Eq.~\eqref{eq:model} is integrated with the Euler scheme with time step $\Delta t=0.03$.

\begin{figure}[t]
\centering
\includegraphics[width=\linewidth]{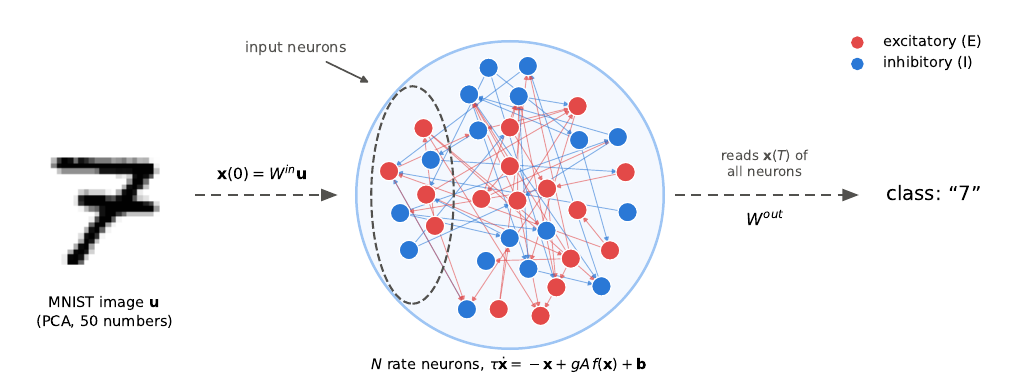}
\caption{Reservoir scheme. An MNIST image initializes the state of a subset of input neurons (dashed). The recurrent network of excitatory (red) and inhibitory (blue) firing-rate neurons, with fixed random connectivity obeying Dale's principle, evolves for a time $T$. A linear readout, trained by ridge regression onto the one-hot encoding of the labels (a least-squares classifier, Sec.~\ref{sec:model}), maps the final state of all neurons to the class label.}
\label{fig:scheme}
\end{figure}

\paragraph{Dale connectivity.} A fraction $f_E$ of the neurons is excitatory and the remaining fraction $f_I=1-f_E$ is inhibitory. Column $j$ of $A$ contains the outgoing weights of neuron $j$, and its sign is fixed:
\begin{equation}
A_{ij}=\frac{1}{\sqrt N}\,s_j\,|\xi_{ij}|,\qquad \xi_{ij}\sim\mathcal N(0,1),\qquad
s_j=\begin{cases}+1 & j\ \text{excitatory},\\ -k & j\ \text{inhibitory},\end{cases}
\label{eq:dale}
\end{equation}
for all $i,j$. The parameter $k$ sets the relative strength of inhibitory synapses, $k=1$ corresponding to equal strengths.

The factor $1/\sqrt N$ is the standard scaling of random networks~\cite{sompolinsky1988chaos}. 

As a reference we use the \emph{unconstrained} network $A_{ij}=\xi_{ij}/\sqrt N$, built from the same random numbers $\xi_{ij}$ with their original sign. For a given random seed the two networks (Dale and unconstrained) also share input weights and biases, so that all comparisons are paired.

\paragraph{Reservoir scheme.} The scheme is sketched in Fig.~\ref{fig:scheme}. The task is image classification: given an image, the network must return the class it belongs to. We use two standard datasets of $28\times28$ grey-scale images, each divided into ten classes: MNIST~\cite{lecun1998gradient}, which contains handwritten digits from 0 to 9, and Fashion-MNIST~\cite{xiao2017fashion}, which contains pictures of clothing items. An image is thus a list of $784$ pixel intensities, and to present it to the network we must turn it into the initial values $x_i(0)$ of some of the neurons. This is done in two steps, a compression of the image and a random projection onto the input neurons. Each image is first reduced by principal component analysis to a vector $\mathbf u\in\mathbb R^d$ of $d=50$ components $u_a$. Each component is then standardized, i.e.\ shifted and rescaled to zero mean and unit variance, with the mean and the standard deviation computed on the training images; the same transformation is applied to the validation and test images. The image is then written into the initial state of a subset of $N_{in}$ input neurons,
\begin{equation}
x_i(0)=\sum_{a=1}^{d}W^{in}_{ia}\,u_a,\qquad W^{in}_{ia}\sim\mathcal N(0,1/d),
\label{eq:input}
\end{equation}
while all other neurons start from $x_i(0)=0$. Like the connectivity, the input matrix $W^{in}$ is random and fixed, and is not trained. The network evolves according to Eq.~\eqref{eq:model}, with no further input, up to a readout time $T$, expressed in units of $\tau$. At that time the state $\mathbf x(T)$ of all the $N$ neurons is fed to a linear readout $W^{out}$, the only trained component of the model. 

The readout is obtained by ridge regression, as is standard in reservoir computing~\cite{jaeger2001echo,lukosevicius2009reservoir}: $W^{out}$ minimizes the squared distance between $W^{out}\mathbf x(T)$ and a desired output vector, plus a penalty $\alpha|W^{out}|^2$ that limits overfitting. For classification, the desired output is the one-hot encoding of the label, with entries $+1$ for the true class and $-1$ for the others (using $\pm1$ instead of $1$ and $0$ leaves the predicted class unchanged). In other words, although the task is a classification, the readout is trained as a regression onto the label vectors, a scheme known as a least-squares classifier~\cite{bishop2006pattern,hastie2009elements}: each of the ten outputs is fitted to be $+1$ on the images of its class and $-1$ on all the others, and the predicted class is the one with the largest output.


The regularization strength $\alpha$ is chosen on a logarithmic grid by leave-one-out cross-validation, i.e.\ by minimizing the error made on each training image by the readout fitted on all the other ones. Training thus reduces to the solution of a linear system, and no gradient is ever propagated through the network.

\paragraph{Parameters and protocol.} In the baseline setting we take $g=0.75$, which keeps the bulk of the spectrum of the connectivity well inside the region of stability, $g\rho<1$ (Sec.~\ref{sec:spectrum}), equal synaptic strengths ($k=1$), a readout time $T=2$, the same for training and testing, and $N=2000$ neurons, of which $N_{in}=N/5$ receive the input. Since the $u_a$ are standardized and $W^{in}_{ia}$ has variance $1/d$, the initial state of each input neuron has unit variance, the same as the bias: input and bias thus enter the dynamics with comparable strength. In the following we vary $N$, the dataset, $k$ and $T$ in turn.

\begin{figure}[t]
\centering
\includegraphics[width=\linewidth]{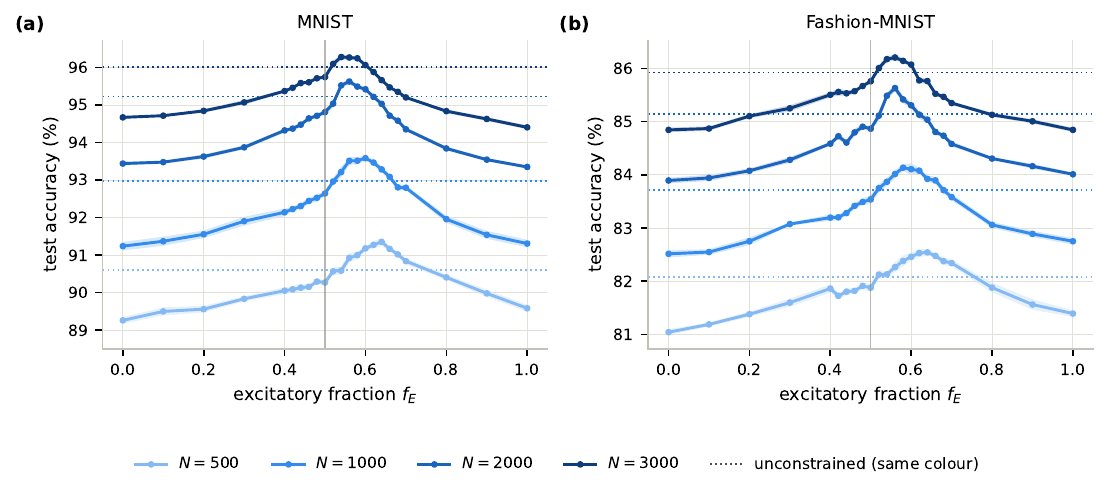}
\caption{Test accuracy as a function of the excitatory fraction $f_E$ on MNIST (a) and Fashion-MNIST (b), for four network sizes ($N_{in}=N/5$ input neurons, $k=1$, $T=2$). Lines: mean over 10 networks; bands: standard error, about $0.05$ points and therefore barely visible. Dotted lines: unconstrained networks of the same size, mean over the same 10 seeds (the standard error, below 0.1 points, is not shown). The vertical line marks $f_E=1/2$, where the mean weight vanishes.}
\label{fig:sizes}
\end{figure}

For both datasets the readout is trained on 50\,000 images, the position of the optimum is estimated on 10\,000 validation images, and accuracies are reported on the 10\,000 test images. Each point is averaged over 10 independent networks (seeds). The optimum $f_E^*$ is located at the vertex of a parabola through the five grid points around the best validation accuracy, and its 95\% confidence interval is obtained by bootstrap over seeds. Near the optimum the grid in $f_E$ has step 0.02.

\section{Results}

In this section we present the main results of our study. We first show that the test accuracy has a clear interior maximum as a function of the excitatory fraction $f_E$, and that this optimum is robust across network sizes and datasets. We then show that the optimum moves with the readout time $T$, i.e. the integration time of Eq. \eqref{eq:model}, and we explain this dependence through the spectrum of the connectivity matrix. Finally, we derive how the optimum depends on the strength of inhibition and on the network size.

\subsection{Dale's principle yields an optimal excitatory fraction}\label{sec:optimum}

Figure~\ref{fig:sizes} shows the test accuracy as a function of $f_E$ for four network sizes. On both datasets, and for every size, the curve displays a clear interior maximum at a slight excess of excitation. Purely inhibitory ($f_E=0$) and purely excitatory ($f_E=1$) networks lose about two points with respect to the optimum. For $N=2000$ on MNIST the optimum is located at $f_E^*=0.565$ (95\% CI $[0.562,0.567]$), where the test accuracy reaches $95.63\%$, against $95.23\%$ for the unconstrained network. Notice that the optimum does not coincide with the exact balance $f_E=1/2$, at which the Dale network performs slightly worse than the unconstrained one.

The accuracy increases with the size of the reservoir, from $91.3\%$ at $N=500$ to $96.3\%$ at $N=3000$ on MNIST. Larger networks do even better: a network of $N=20\,000$ neurons, with the composition predicted by Eq.~\eqref{eq:scaling} below, reaches $98.0\%$ (mean of 3 networks, with the ridge regularization chosen on the validation set). For comparison, a multilayer perceptron trained by backpropagation on the same 50-dimensional input reaches $98.4\%$, and a linear classifier $85.3\%$. We stress that our aim is not to propose a competitive architecture that improves on benchmark results, but to introduce elements of neuroscience, here Dale's principle, into a learning machine and to understand their effect on its performance.

\begin{figure}[t]
\centering
\includegraphics[width=0.9\linewidth]{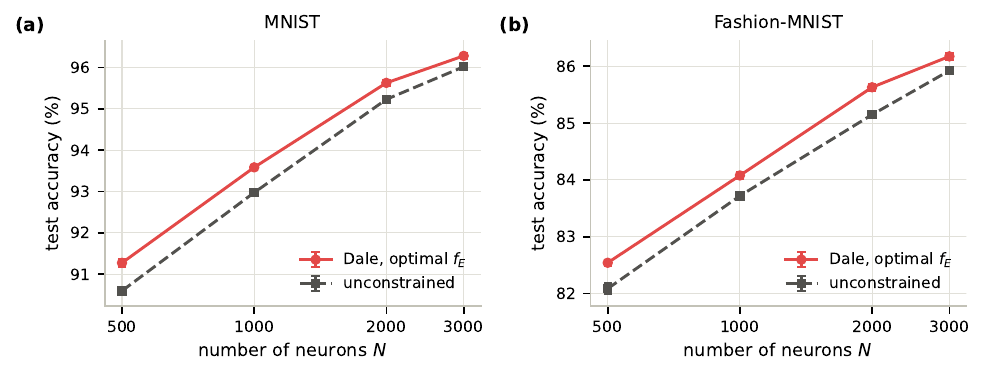}
\caption{Test accuracy of the Dale network at its optimal $f_E$ (red) and of the unconstrained network (grey) as a function of $N$, for MNIST (a) and Fashion-MNIST (b). Mean over 10 networks, error bars: standard error. The Dale network is more accurate in 77 of the 80 paired comparisons. As a fraction of the residual error of the unconstrained network the gain is roughly independent of $N$, about 7--9\% for MNIST and 2--3\% for Fashion-MNIST.}
\label{fig:gain}
\end{figure}

As shown in Fig.~\ref{fig:gain}, the optimal Dale network outperforms its unconstrained counterpart at every size and on both datasets. The advantage is small, and it shrinks in absolute terms as all networks approach their ceiling, but it is systematic.

Fashion-MNIST is a harder task, and at the optimum the accuracy grows from $82.5\%$ ($N=500$) to $86.2\%$ ($N=3000$). Nevertheless, the accuracy curves have the same shape as for MNIST and, remarkably, the optimum lies at the same position, as shown in Tab.~\ref{tab:optima}.

\begin{table}[t]
\centering\small
\begin{tabular}{lcccc}
\toprule
& $N=500$ & $N=1000$ & $N=2000$ & $N=3000$\\
\midrule
$f_E^*$, MNIST & 0.627 & 0.593 & 0.565 & 0.552\\
$f_E^*$, Fashion-MNIST & 0.633 & 0.602 & 0.569 & 0.553\\
\bottomrule
\end{tabular}
\caption{Optimal excitatory fraction (vertex on the validation set) for the two datasets and four network sizes ($k=1$, $T=2$).}
\label{tab:optima}
\end{table}

\begin{figure}[t]
\centering
\includegraphics[width=\linewidth]{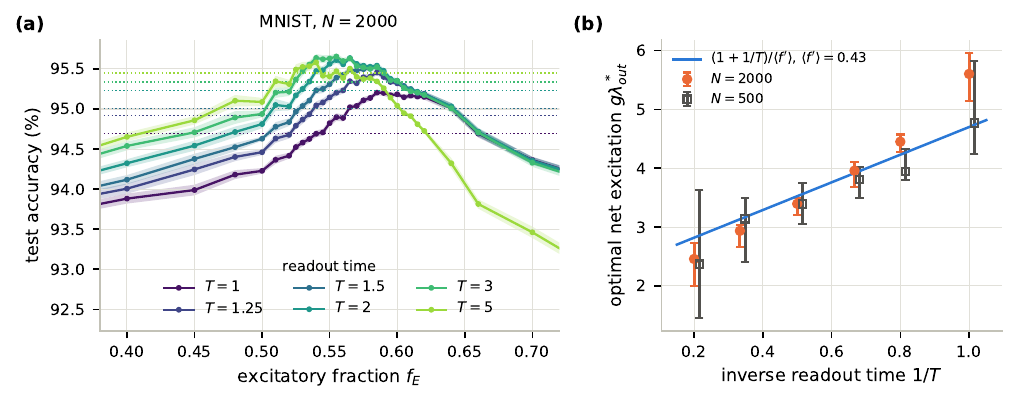}
\caption{
(a) Test accuracy versus the excitatory fraction for six readout times $T$ (MNIST, $N=2000$, $k=1$). Each point is the mean over independent networks: 30 near the optimum ($0.52\le f_E\le0.62$) and 10 elsewhere; shades: standard error. Dotted lines: unconstrained networks, mean over 10 networks (standard error below 0.1 points). (b) Optimal net excitation $\lout^*$ versus $1/T$, for $N=2000$ and $N=500$. The optimal fraction $f_E^*$ is the vertex of a parabola fitted to the validation accuracy near its maximum (error bars: 95\% bootstrap interval over networks), and is converted into $\lout^*$ through Eq.~\eqref{eq:outlier}. Line: Eq.~\eqref{eq:time}, with no fitted parameter; $\langle f'\rangle=0.43$ is the slope of the activation function averaged over neurons, time and test images at the optimum, and over the six readout times.
}
\label{fig:time}
\end{figure}

The two sets coincide within the confidence intervals, which suggests that the position of the optimum is a property of the network rather than of the data. Besides its composition, the network has two natural control parameters: its size $N$, whose effect on the optimum is already visible in Fig.~\ref{fig:sizes}, and the time $T$ available for processing. To understand what sets the optimum we vary them in turn, starting from $T$.

\subsection{The optimum moves with the processing time}\label{sec:time}

We repeated the scan of Fig.~\ref{fig:sizes} at the baseline size, $N=2000$, for readout times $T$ between 1 and 5 (Fig.~\ref{fig:time}a). For every $T$ the accuracy has an interior maximum, but its position depends on $T$: the shorter the readout time, the larger the excess of excitation required. The optimum moves from $f_E^*\simeq0.60$ at $T=1$ to $f_E^*\simeq0.55$ at $T=5$. A longer readout time helps both the constrained and the unconstrained network, but the Dale network keeps its advantage: the best accuracy grows from 95.2\% at $T=1$ to about 95.6\% for $T=2$--5, against 94.7\% and 95.2--95.4\% for the unconstrained network. For $f_E$ well below the optimum a longer time always helps, while above it, the curves for $T\le3$ coincide and the one for $T=5$ falls steeply: when the excitation is too strong, a longer time only drives the network further into saturation.

\paragraph{Processing time in physical units.} Time is measured in units of $\tau$, the time over which the rate of a neuron follows a change of its input, which in firing-rate models is of the order of 10--20\,ms~\cite{dayan2001theoretical}. The readout times considered here, $T=1$--5, thus correspond to 10--100\,ms, and those at which the accuracy is highest, $T=2$--5, to 20--100\,ms. This is compatible with the time available to a single cortical area: rapid visual categorization is completed within about 150\,ms~\cite{thorpe1996speed}, a time shared among several processing stages, which leaves each area a window of a few tens of milliseconds~\cite{thorpe2001seeking}. Within this rough correspondence, the model suggests that circuits operating on shorter time windows benefit from a stronger excess of excitation.

To understand why the optimum depends on the readout time, and in which way, we turn to the spectrum of the connectivity matrix.

\subsection{The spectrum of the connectivity matrix}\label{sec:spectrum}

\paragraph{Why the spectrum matters.} Consider two slightly different inputs, and let $\delta\mathbf x(t)$ be the difference between the two trajectories of Eq.~\eqref{eq:model}. To linear order,
\begin{equation}
\delta\dot{\mathbf x}=\bigl[-I+gA\,D(t)\bigr]\,\delta\mathbf x,\qquad D(t)=\mathrm{diag}\bigl(f'(x_1(t)),\dots,f'(x_N(t))\bigr).
\label{eq:linear}
\end{equation}
Silent neurons ($x<0$, hence $f=0$) and saturated neurons ($x\gtrsim1.8$, hence $f\simeq1$) have $f'\simeq0$: their current $x$ still integrates the input, but small differences in it are not transmitted to the rest of the network. If we replace $D$ by the mean slope $\langle f'\rangle$ of the neurons, Eq.~\eqref{eq:linear} becomes $\delta\dot{\mathbf x}=(-I+g\langle f'\rangle A)\,\delta\mathbf x$, and a perturbation along an eigenvector of $A$ with eigenvalue $\lambda$ evolves as $e^{(g\lambda\langle f'\rangle-1)t}$. Modes with $g\,\mathrm{Re}\,\lambda\,\langle f'\rangle<1$ decay, so that the differences between inputs that they carry fade before the readout. Modes with $g\,\mathrm{Re}\,\lambda\,\langle f'\rangle>1$ grow and spread the input over the network, until saturation stops them. For the network to be responsive at the readout time we need the fastest mode, associated with the eigenvalue $\lambda_{\max}$ of largest real part, to have a growth time comparable with $T$, $(g\lambda_{\max}\langle f'\rangle-1)\,T\simeq1$, that is
\begin{equation}
g\lambda_{\max}^*\simeq\frac{1}{\langle f'\rangle}\Bigl(1+\frac1T\Bigr).
\label{eq:time}
\end{equation}
This argument is only qualitative, but Eq.~\eqref{eq:time} relates the readout time to the leading eigenvalue of the connectivity matrix, and suggests that the dependence of the optimum on $T$ reflects the spectrum of $A$. A self-consistent description of the population, which does not rely on a constant slope, is given in App.~\ref{app:meanfield}. We now compute this spectrum.

\paragraph{Mean and fluctuations of the weights.} Let us write $|\xi_{ij}|=m+\eta_{ij}$, where $m=\mathbb E|\xi|=\sqrt{2/\pi}$ and the $\eta_{ij}$ are independent, with zero mean and variance $v=1-2/\pi$. The Dale matrix of Eq.~\eqref{eq:dale} then splits into the sum of two terms,
\begin{equation}
A=M+R,\qquad M_{ij}=\frac{m\,s_j}{\sqrt N},\qquad R_{ij}=\frac{s_j\,\eta_{ij}}{\sqrt N}.
\label{eq:decomposition}
\end{equation}
The first term is deterministic and collects the mean of the weights; the second is random and describes their fluctuations around the mean.

\paragraph{Spectrum of $M$.} The mean part reads
\begin{equation}
M=\frac{m}{\sqrt N}\begin{pmatrix}
s_1 & s_2 & \cdots & s_N\\
s_1 & s_2 & \cdots & s_N\\
\vdots & \vdots & & \vdots\\
s_1 & s_2 & \cdots & s_N
\end{pmatrix}=\frac{m}{\sqrt N}\,\mathbf 1\,\mathbf s^\top .
\label{eq:M}
\end{equation}
All its rows are equal, so that its $N$ columns are all proportional to the uniform vector $\mathbf 1=(1,\dots,1)^\top$, and $M$ has rank one. Its kernel, made of the vectors orthogonal to $\mathbf s$, has dimension $N-1$ and therefore the eigenvalue 0 has multiplicity $N-1$. The remaining eigenvalue follows from the trace, which equals the sum of the eigenvalues:
\begin{equation}
c=\mathrm{tr}\,M=\frac{m}{\sqrt N}\sum_{i=1}^Ns_i=m\sqrt N\,(f_E-kf_I).
\label{eq:c}
\end{equation}
Since the rows of $M$ are equal, it follows that $M\mathbf 1=\frac{m}{\sqrt N}(\mathbf s^\top\mathbf 1)\,\mathbf 1=c\,\mathbf 1$: the eigenvector associated with $c$ is the uniform vector. Because the mean of the weights adds up coherently over the $N$ inputs, $c$ grows as $\sqrt N$. Notice also that $M$ couples each neuron to a single collective variable: $M\mathbf u=\frac{m}{\sqrt N}(\mathbf s^\top\mathbf u)\,\mathbf 1$ depends on $\mathbf u$ only through $\mathbf s^\top\mathbf u=\sum_{j\in E}u_j-k\sum_{j\in I}u_j$, the difference between the total excitatory and inhibitory activity, and feeds it back equally to all neurons. As we discuss below, the strength of this collective feedback, the net excitation, is what controls the position of the optimum.

\begin{figure}[t]
\centering
\includegraphics[width=\linewidth]{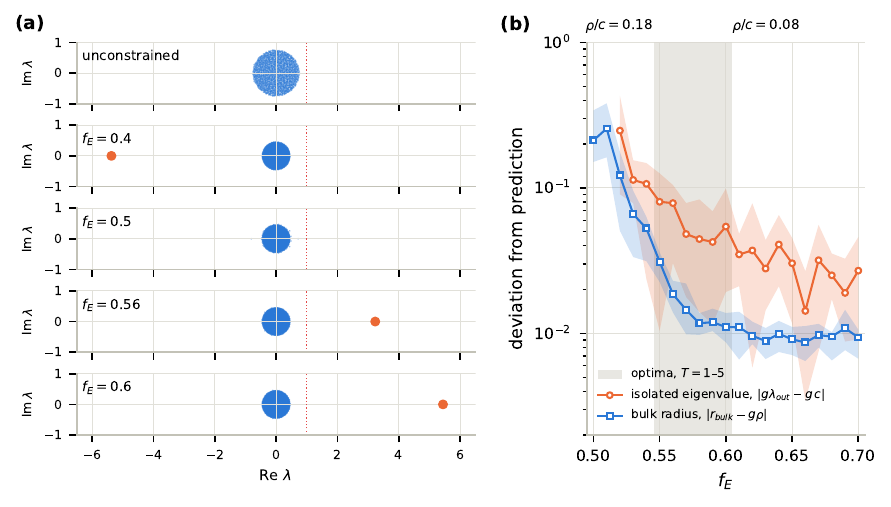}
\caption{(a) Eigenvalues of the connectivity matrix $gA$ in the complex plane ($N=2000$, $g=0.75$, $k=1$, one network), computed numerically for the unconstrained network and for Dale networks with increasing $f_E$. Orange: isolated eigenvalue $\lout$. Dotted line: $\mathrm{Re}\,\lambda=1$. (b) Deviation of the isolated eigenvalue from its leading-order value $gc$, Eq.~\eqref{eq:outlier}, and of the radius of the bulk from $g\rho$, Eq.~\eqref{eq:bulk}, as a function of $f_E$ (logarithmic scale; line: mean over 10 networks; band: spread over the 10 networks, 16th--84th percentile, i.e.\ $\pm1\sigma$ for a Gaussian distribution). Grey band: range of the optimal $f_E$ found for readout times $T=1$--5 (Fig.~\ref{fig:time}); the labels give $\rho/c$ at its edges. The isolated eigenvalue is shown only where it lies clearly outside the bulk, $gc>1.5\,g\rho$, i.e.\ from $f_E=0.52$; closer to $f_E=1/2$ it merges with the bulk, whose measured radius is then larger than $g\rho$.}
\label{fig:spectrum}
\end{figure}

\paragraph{Spectrum of $R$.} The entries of $R$ are independent, with zero mean and variance $\mathbb E R_{ij}^2=v\,s_j^2/N$. Up to the factor $s_j/\sqrt N$, each of them is a half-normal variable shifted to zero mean, which has a bounded density and finite moments of all orders. These are the hypotheses of a theorem by Alt, Erd\H{o}s and Kr\"uger~\cite{alt2021spectral}: for a random matrix with independent, centred entries, all with variance of order $1/N$, the eigenvalues are confined at large $N$ within a disc centred at the origin, of radius $\sqrt{\varrho(S)}$, where $\varrho(S)$ is the spectral radius of the matrix of variances $S_{ij}=\mathbb E R_{ij}^2$. The theorem does not require the entries to be identically distributed, which matters here, since excitatory and inhibitory columns have opposite signs and different variances. Here $S_{ij}=v\,s_j^2/N$ depends only on the column: it equals $v/N$ for the $f_EN$ excitatory columns and $k^2v/N$ for the $f_IN$ inhibitory ones. As for $M$, all rows of $S$ are equal and $S$ has rank one, so that its only non-zero eigenvalue is its trace, $\varrho(S)=\mathrm{tr}\,S=v\,(f_E+k^2f_I)$. The eigenvalues of $R$ therefore lie in a disc of radius
\begin{equation}
\rho=\sqrt{v\,(f_E+k^2f_I)} .
\label{eq:bulk}
\end{equation}
For $k=1$ all entries have the same variance $v/N$, and $\rho=\sqrt v\simeq0.60$ for every $f_E$. For the unconstrained network $\rho=1$.

\paragraph{Spectrum of $A$.} When $M$ and $R$ are summed, neither spectrum is much perturbed. To see why, we write
\begin{equation}
A=c\,\bigl(M'+\varepsilon R'\bigr),\qquad M'=\frac Mc,\qquad R'=\frac R\rho,\qquad \varepsilon=\frac\rho c ,
\label{eq:rescaled}
\end{equation}
where $M'$ has eigenvalues 1 and 0 and $R'$ has its eigenvalues in the unit disc. When the isolated eigenvalue of $M$ lies well outside the disc of $R$, $\varepsilon$ is small, and the spectrum of $A$ follows from perturbation theory~\cite{asllani2014turing}, non-degenerate for the eigenvalue 1 of $M'$ and degenerate for its eigenvalue 0, which has multiplicity $N-1$. The corrections can be computed order by order in $\varepsilon$; here we only need the leading order. To leading order, the eigenvalues of $A$ are those of $R$, filling the disc of radius $\rho$, plus one isolated real eigenvalue,
\begin{equation}
\lambda_{\mathrm{out}}\simeq c=\sqrt{\tfrac{2}{\pi}}\,\sqrt N\,(f_E-kf_I)
\ \xrightarrow{\;k=1\;}\ \sqrt{\tfrac{2}{\pi}}\,(2f_E-1)\sqrt N ,
\label{eq:outlier}
\end{equation}
which exists when $|c|>\rho$. The corrections are small when $\rho/c$ is small: the isolated eigenvalue is shifted by an amount of order $\rho/c$, and the radius of the disc changes by a relative amount of the same order. Figure~\ref{fig:spectrum}a shows the eigenvalues of $gA$, computed numerically for one network of the simulations: changing $f_E$ moves the isolated eigenvalue along the real axis, following Eq.~\eqref{eq:outlier}, while the bulk does not change. Figure~\ref{fig:spectrum}b quantifies the deviations of the spectrum of $A$ from Eqs.~\eqref{eq:bulk} and~\eqref{eq:outlier}. They decrease as $f_E$ moves away from $1/2$, and in the region of the optima, where $\rho/c\simeq0.1$--0.2, they amount to a few percent of the predicted values.

\paragraph{Net excitation.} The connectivity entering Eq.~\eqref{eq:model} is $gA$, whose bulk has radius $g\rho$ ($\simeq0.45$ for $k=1$) and whose isolated eigenvalue is $\lout$. We call $\lout$, given at leading order by Eq.~\eqref{eq:outlier}, the \emph{net excitation} of the network: it is proportional to the mean synaptic weight, i.e.\ to the excess of the total excitatory over the total inhibitory weight.

Since $g\rho<1$, the modes of the bulk decay whatever the state of the network, and the isolated eigenvalue is the only one that can satisfy Eq.~\eqref{eq:time}. The composition of the network thus enters the dynamics through a single number, the net excitation, whose optimal value should depend on the readout time but not on the size of the network. Both predictions are confirmed in Fig.~\ref{fig:time}b: the optimal net excitation decreases linearly in $1/T$ and agrees, within the uncertainty, for $N=500$ and $N=2000$. Equation~\eqref{eq:time}, which has no free parameters, captures its scale but not the exact slope; a self-consistent mean-field description of the population reproduces the dependence on $T$ more closely (App.~\ref{app:meanfield}). What matters for the computation is therefore the mean excitation of the network rather than the detailed sign structure of its connectivity, in agreement with Ref.~\cite{srinivasan2025boosting}, where reservoirs obeying Dale's principle and reservoirs with shuffled connections were found to perform similarly. Dale's principle can then be seen as the biological way of imposing this net excitation.

\subsection{Inhibitory strength and network size set the optimal composition}\label{sec:composition}

Since the composition of the network enters the dynamics only through the net excitation, and the optimal net excitation does not depend on the size of the network, the optimum can be predicted for any strength of inhibition and any size. The mean weight, and with it $\lout$, is proportional to $f_E-kf_I$ (Eq.~\eqref{eq:c}): it vanishes at the balance point where the total excitatory and inhibitory weights compensate, $f_E=k(1-f_E)$, that is at $f_E=k/(1+k)$. The optimum lies slightly above this point, where the net excitation reaches $\lout^*$; inverting Eq.~\eqref{eq:outlier},
\begin{equation}
f_E^*\simeq\frac{1}{1+k}\left(k+\frac{\lout^*}{g\sqrt{2/\pi}\,\sqrt N}\right).
\label{eq:scaling}
\end{equation}
The first term is the balance point, set by the relative strength of inhibition; the second is the excess of excitation required by the dynamics, which depends on the readout time through $\lout^*$ and decreases with the size of the network as $N^{-1/2}$. From the optimum measured for $k=1$ at $N=2000$ and $T=2$, $f_E^*=0.565$, we obtain $\lout^*\simeq3.5$, which we use below with no further parameter.

\begin{figure}[t]
\centering
\includegraphics[width=\linewidth]{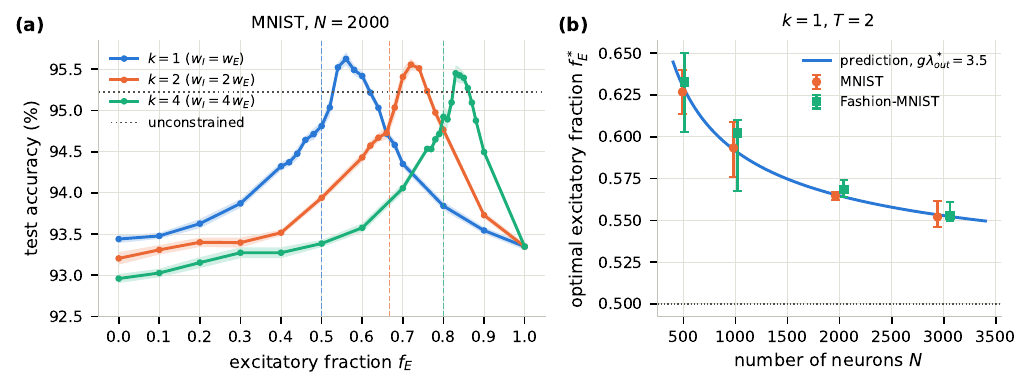}
\caption{(a) Test accuracy versus $f_E$ for inhibitory synapses $k=1,2,4$ times stronger than excitatory ones (MNIST, $N=2000$, 10 networks; shaded: standard error). Dashed vertical lines: balance point, where the mean weight vanishes, $f_E=k/(1+k)$. Dotted line: unconstrained network, mean over the same 10 seeds. (b) Optimal excitatory fraction versus the number of neurons (vertex on the validation set, 95\% bootstrap interval; $k=1$, $T=2$). Line: Eq.~\eqref{eq:scaling} with $\lout^*=3.5$, measured at $N=2000$ on MNIST.}
\label{fig:composition}
\end{figure}

\paragraph{Stronger inhibition moves the optimum towards cortical values.} In cortex inhibitory neurons are a minority, but their synapses are generally considered stronger~\cite{braitenberg1998cortex,markram2004interneurons}, and are modelled as such. How much stronger is not sharply defined, since it depends on the quantity being compared: in terms of the somatic potential a single inhibitory connection is only about 1--2 times as strong as an excitatory one~\cite{holmgren2003pyramidal,avermann2012microcircuits}, while in terms of conductance it is several times stronger, roughly 3--8 times~\cite{packer2011dense,xue2014equalizing,haider2006neocortical,rudolph2007inhibitory}. In our model this corresponds to taking $k>1$ in Eq.~\eqref{eq:dale}, and Eq.~\eqref{eq:scaling} predicts that the optimum moves to just above the balance point $k/(1+k)$.

This is indeed what we observe in Fig.~\ref{fig:composition}a. For $k=2$ the optimum is found at $f_E^*=0.720$ ($[0.715,0.728]$) and for $k=4$ at $f_E^*=0.838$ ($[0.836,0.845]$), close to the values 0.710 and 0.826 given by Eq.~\eqref{eq:scaling} with $\lout^*=3.5$ from $k=1$. The residual shift towards excitation corresponds to a somewhat larger optimal net excitation ($\lout^*\simeq4.3$ and 5.1), and is consistent with the larger random part of the connectivity for $k>1$ ($g\rho\simeq0.61$ and 0.84 at the optimum), which the argument above neglects. The height of the maximum is unchanged (95.4--95.6\%), whereas the advantage over the unconstrained network becomes compatible with zero (+0.18 and +0.22 points). With inhibitory synapses about four times stronger than excitatory ones, the optimal composition falls close to the excitatory fraction observed in cortex, $f_E\approx0.8$. This coincidence should not be overstated: the value $k=4$ is also the one commonly adopted in models of balanced cortical networks~\cite{brunel2000dynamics}, precisely because with 80\% of excitatory neurons it makes the total excitatory and inhibitory weights equal, $k=N_E/N_I$. What our results add is that the optimum lies just above this balance point, at a distance set by the processing time and by the network size, Eq.~\eqref{eq:scaling}.

\paragraph{Network size.} For $k=1$, Eq.~\eqref{eq:scaling} predicts that the optimum approaches $f_E=1/2$ as $N^{-1/2}$, in agreement with the trend of Fig.~\ref{fig:sizes} and with the optima of Tab.~\ref{tab:optima} on both datasets (Fig.~\ref{fig:composition}b). At the optimum the mean excitatory and inhibitory inputs of a neuron both grow as $\sqrt N$, while their difference, $\lout^*\langle f\rangle$ for a mean rate $\langle f\rangle$, does not depend on $N$. The best-performing networks are therefore balanced in the sense of Ref.~\cite{vanvreeswijk1996chaos}: excitation and inhibition cancel at leading order, leaving a net excitatory input of order one. This balance was not imposed but selected by the accuracy.

\section{Conclusions}\label{sec:conclusions}

We studied a reservoir computer made of continuous-variable firing-rate neurons, whose random connectivity obeys Dale's principle and in which only a linear readout is trained, in closed form and without backpropagation. The model retains some features of biological circuits, such as non-negative and saturating firing rates and a connectivity that respects Dale's principle, and it computes through the intrinsic dynamics of an untrained network, a scheme reminiscent of the way cortical responses build on spontaneous activity.

The main result is that an optimal composition exists. The accuracy displays a sharp maximum at a slight excess of excitatory neurons, $f_E^*\simeq0.55$--$0.63$ for $N=500$--$3000$ with equal synaptic strengths. The maximum is present for all the network sizes we considered, and it falls at the same position for MNIST and Fashion-MNIST. At the optimum the Dale network is also slightly more accurate than the same network without sign constraints.

The position of the optimum is controlled by a single quantity, the net excitation $\lout$, i.e.\ the isolated eigenvalue produced by the mean of the Dale matrix. What matters for the computation is thus the mean excitation of the network rather than the detailed sign structure of its connectivity, and Dale's principle can be seen as the biological way of imposing it. A simple argument based on the linearized dynamics shows that this eigenvalue sets the growth rate of the collective mode of the network, and that its optimal value should match the time available for processing. Accordingly, the optimal net excitation decreases linearly with $1/T$, and does not depend on the size of the network. Measured at a single size, it predicts the optimum at all the others: the scaling $f_E^*-\tfrac12\propto N^{-1/2}$ follows, and matches the measured optima. At the optimum the network is nearly balanced, with a residual excitation of order one.

With inhibitory synapses $k$ times stronger than excitatory ones, the optimum moves to just above $k/(1+k)$, and for $k=4$ it reaches $f_E^*\simeq0.84$, close to the fraction of excitatory neurons in the cortex. The dependence on the readout time, finally, offers a link with biology. With a neuronal time constant $\tau\simeq10$--20\,ms, the readout times at which the accuracy is highest correspond to 20--100\,ms, the window available to a single cortical area during rapid visual categorization~\cite{thorpe1996speed,thorpe2001seeking}. Within this rough correspondence, the model suggests that circuits that operate on shorter time windows benefit from a stronger excess of excitation.

Natural extensions of this work include the role of noise in the dynamics, structured rather than fully random connectivity, and the combination of Dale-constrained dynamics with the attractor-based training schemes developed in Refs.~\cite{chicchi2025deterministic,gagliani2026train}.

\backmatter

\bmhead{Acknowledgements}
Generative artificial intelligence tools (Claude, Anthropic) were used to assist in text and code writing.

\bmhead{Declarations}
The authors declare no competing interests.

\bmhead{Data and code availability}
The code and the data that support the findings of this study are openly available at \url{https://github.com/diegofebbe/dale-reservoir}.

\begin{appendices}
\renewcommand{\theHfigure}{A\arabic{figure}}\renewcommand{\theHtable}{A\arabic{table}}\renewcommand{\theHequation}{A\arabic{equation}}

\section{Mean-field description}\label{app:meanfield}

The estimate of Eq.~\eqref{eq:time} treats the slopes $f'(x_i)$ as a constant, equal to their measured average, and therefore captures the scale of the optimal net excitation but not its precise dependence on $T$. Here we describe the population of neurons self-consistently, with no input measured on the network, and compute how many neurons are in the responsive range of the activation function during the dynamics. The net excitation that maximizes this number turns out to be close to the optimum of the accuracy at every readout time.

\paragraph{Single-neuron equation.} With the decomposition of Eq.~\eqref{eq:decomposition}, the recurrent input of neuron $i$ splits exactly into two terms,
\begin{equation}
g\sum_jA_{ij}f(x_j)=\frac{gm}{\sqrt N}\sum_js_jf(x_j)\;+\;g\sum_jR_{ij}f(x_j).
\label{eq:recurrent}
\end{equation}
We simplify them under three approximations, which become exact for large $N$ (the first two) or at long times (the third).

\emph{(i) Mean input.} The sign $s_j$ of a neuron is a property of its outgoing weights, i.e.\ of the column $j$ of $A$, while the inputs that the neuron receives are set by the row $j$; input and non-input neurons, moreover, have the same excitatory fraction. The rate $f(x_j)$ is therefore statistically independent of $s_j$, and we approximate the first term by its expected value,
\begin{equation}
\begin{aligned}
\frac{gm}{\sqrt N}\sum_j s_jf(x_j)
&\simeq\frac{gm}{\sqrt N}\sum_j\mathbb E\bigl[s_jf(x_j)\bigr]
=\frac{gm}{\sqrt N}\sum_j\mathbb E[s_j]\,\mathbb E\bigl[f(x_j)\bigr]\\
&=\frac{gm}{\sqrt N}\,(f_E-kf_I)\sum_j\mathbb E\bigl[f(x_j)\bigr]\\
&=\frac{gm}{\sqrt N}\,N(f_E-kf_I)\,\langle f\rangle
\simeq\lout\,\langle f\rangle,
\end{aligned}
\end{equation}
(see Eqs. \eqref{eq:c}, \eqref{eq:outlier}),
where $\langle f\rangle(t)$ is the rate averaged over the population. We neglect the fluctuations of this term around its mean value, which are the same for all neurons since the first term of Eq. \eqref{eq:recurrent} does not depend on $i$.

\emph{(ii) Random input.} With $R_{ij}=(|\xi_{ij}|-m)s_j/\sqrt{N} \equiv\eta_{ij}s_j/\sqrt N$, the second term reads
\begin{equation}
X_i\equiv g\sum_jR_{ij}f(x_j)=\frac{g}{\sqrt N}\sum_j\eta_{ij}\,s_j\,f(x_j),
\label{eq:app_auxiliary_variable}
\end{equation}
where $\mathbb E\,\eta_{ij}=0$ and $\mathrm{Var}\,\eta_{ij} = v$ $\forall \,i,j$ (see Sec.~\ref{sec:spectrum}).
For large $N$ we treat the $\eta_{ij}$ as independent of the signs and of the rates,\footnote{Intuitively, $\eta_{ij}$ sets how strongly neuron $i$ listens to neuron $j$, whereas the activity of $j$ is set by how strongly $j$ listens to the others: $\eta_{ij}$ can affect $f(x_j)$ only through the influence of $i$ back on $j$, which is one among $N$ inputs to $j$ and, since $A$ is not symmetric, bears no relation to $\eta_{ij}$. The only direct dependency passes through the self-connection $\eta_{ii}$, which acts directly on $x_i$; it is one among the $N$ inputs to $i$. These terms are neglected for large $N$. More precisely, this argument can be formalized through the cavity method~\cite{mezard1987spin}.} so that $\mathbb E X_i=0$ and
\begin{equation}
\begin{aligned}
\mathrm{Var}\,X_i
&=\frac{g^2}{N}\sum_{j,l}\mathbb E\bigl[\eta_{ij}\eta_{il}\bigr]\,\mathbb E\bigl[s_js_l\,f(x_j)f(x_l)\bigr]\\
&=\frac{g^2v}{N}\sum_j\mathbb E\bigl[s_j^2\bigr]\,\mathbb E\bigl[f(x_j)^2\bigr]\\
&=g^2v\,(f_E+k^2f_I)\,\langle f^2\rangle=g^2\rho^2\langle f^2\rangle ,
\end{aligned}
\end{equation}
where, in the second step, only the terms with $j=l$ survive, since the $\eta_{ij}$ are independent with $\mathbb E[\eta_{ij}\eta_{il}]=v\,\delta_{jl}$. Assuming, as for the mean input, that the rates are independent of the signs, and using $\mathbb E[s_j^2]=f_E+k^2f_I$ and Eq.~\eqref{eq:bulk} for $\rho$, we arrive at the final expression.
Being a sum of $N$ independent contributions, $X_i$ is a Gaussian variable by the central limit theorem. This is the standard dynamic mean-field argument for random networks~\cite{sompolinsky1988chaos}, here with variances that differ between excitatory and inhibitory columns~\cite{kadmon2015transition,mastrogiuseppe2017intrinsically}.


\emph{(iii) Frozen random input.} Equation~\eqref{eq:recurrent} thus becomes
\begin{equation}
\dot x_i=-x_i+\lout\langle f\rangle(t)+X_i(t)+b_i.
\end{equation}
In the exact mean-field theory $X_i(t)$ has zero mean, and so has its contribution to $x_i(t)$, $\int_0^t e^{-(t-t')}X_i(t')\,dt'$, whose variance is
\begin{equation}
\int_0^t\!\!\int_0^t e^{-(2t-t'-t'')}\,C(t',t'')\,dt'\,dt'',
\label{eq:integral_covariance}
\end{equation}
where $C(t',t'')=g^2\rho^2\langle f(x(t'))f(x(t''))\rangle$ is the covariance of $X_i$ between two times. For simplicity we replace $X_i(t)$ by the quenched term $g\rho\sqrt{\langle f^2\rangle(t)}\,z_i$, with $z_i\sim\mathcal N(0,1)$ fixed in time: its variance is exact at every time, while the correlation between different times is set to one. The approximation is exact at the fixed point reached at long times $f(t)\simeq f(\infty)$ for $t>>1$, since $g\rho<1$. Furthermore, for the same reason, the random part of the connectivity does not generate chaotic fluctuations~\cite{sompolinsky1988chaos,mastrogiuseppe2017intrinsically}. During the transient it overestimates the spread of the states, since at each time the variance~\eqref{eq:integral_covariance} is largest when the correlation is one. Note that the error is limited, because the random term is a minor source of spread: its standard deviation, $g\rho\sqrt{\langle f^2\rangle}\le g\rho\simeq0.45$ for $k=1$ (since $f\le1$), is below that of the bias and of the initial state of the input neurons, both equal to one.
The equation for a single neuron then reads
\begin{equation}
\frac{dx_i}{dt}=-x_i+\lout\,\langle f\rangle(t)+g\rho\sqrt{\langle f^2\rangle(t)}\;z_i+b_i .
\label{eq:meanfield}
\end{equation}
The neurons interact only through the two population averages $\langle f\rangle(t)$ and $\langle f^2\rangle(t)$, taken at equal times, which are computed self-consistently. 
The initial condition follows from Eq.~\eqref{eq:input}: for a given image, $x_i(0)$ is a sum of Gaussian weights and is exactly Gaussian across the input neurons, with variance $\|\mathbf u\|^2/d$, which equals one on average over the images. We thus take $x_i(0)\sim\mathcal N(0,1)$ for a fraction $1/5$ of the neurons and $x_i(0)=0$ for the others, and $b_i\sim\mathcal N(0,1)$. Equation~\eqref{eq:meanfield} contains the size of the network only through $\lout$, and the composition only through $\lout$ and $\rho$ (for $k=1$, $\rho=\sqrt v$ for every $f_E$).

\begin{figure}[t]
\centering
\includegraphics[width=0.8\linewidth]{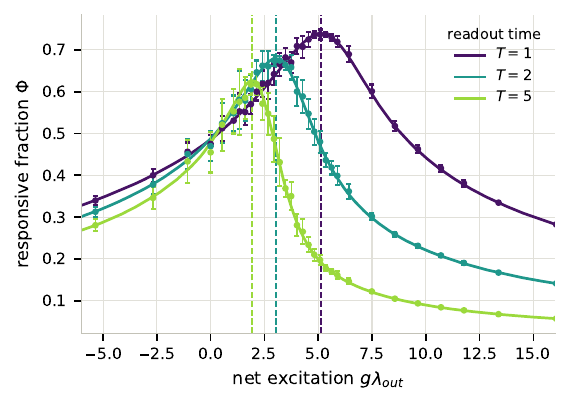}
\caption{(a) Responsive fraction $\Phi$, Eq.~\eqref{eq:phi}, versus the net excitation for readout times $T=1$, 2 and 5. Lines: mean field, Eq.~\eqref{eq:meanfield}; dashed vertical lines: their maxima. Dots: network with $N=2000$, mean over 10 networks; error bars: standard deviation across networks ($k=1$).}
\label{fig:meanfield}
\end{figure}

\paragraph{Responsive neurons.} A neuron transmits a perturbation of its input only while $f'(x_i)$ is not negligible, i.e.\ when it is neither silent nor saturated. We call it \emph{responsive} when $0<f(x_i)<0.95$, and define the responsive fraction averaged over the dynamics,
\begin{equation}
\Phi(\lout,T)=\frac1T\int_0^T\mathrm{Prob}\bigl[0<f(x_i(t))<0.95\bigr]\,dt .
\label{eq:phi}
\end{equation}
A negative or small net excitation leaves most neurons silent, while a large one drives the population into saturation; $\Phi$ has a maximum in between. We solve Eq.~\eqref{eq:meanfield} with the same Euler scheme as the network, for a sample of $20\,000$ neurons, (initialized as described in Sec. \ref{sec:model} and in Eq. \eqref{eq:input}), and compute $\Phi$ on a grid of values of $\lout$. The result is a deterministic curve: the sampling error, of order $1/\sqrt{20\,000}$, is smaller than the width of the lines in Fig.~\ref{fig:meanfield}. In the network, $\Phi$ is measured directly by integrating Eq.~\eqref{eq:model} for 1000 validation images, in 10 networks with $N=2000$; the error bars in Fig.~\ref{fig:meanfield}a give the standard deviation across networks.

As we can see in Fig. \ref{fig:meanfield}, as $T$ decreases the maximum of $\Phi$ moves to larger net excitation: when the time is short, a stronger collective drive is needed to bring the neurons into the responsive range before the readout, while over a long time a weaker one suffices, and a strong one drives them into saturation. 

\end{appendices}

\bibliography{references}

\end{document}